\documentclass[
    aps,
    prl,
    reprint,
    superscriptaddress,
    longbibliography,
    amsmath,
    amssymb
]{revtex4-2}

\usepackage{mathtools}
\usepackage{graphicx}
\usepackage{booktabs}
\usepackage{bm}
\usepackage{xcolor}

\graphicspath{{figures/}}

\definecolor{apsblue}{RGB}{22,63,115}
\usepackage{hyperref}
\hypersetup{
    colorlinks=true,
    linkcolor=apsblue,
    citecolor=apsblue,
    urlcolor=apsblue
}

\newcommand{\prlsec}[1]{%
    \par\noindent\textit{#1.}---\enspace\ignorespaces%
}

\makeatletter
\appdef\frontmatter@title@format{\leftskip=4em plus 1fil\rightskip=\leftskip}
\makeatother

\begin{document}

\title{Finite-Time Coherence and Dissipative-Physics
Identifiability in Extreme-Mass-Ratio Inspirals}

\author{Jingxu Wu}
\email{wuxj@my.msu.ru}
\affiliation{Faculty of Physics,
Lomonosov Moscow State University,
Moscow 119991, Russia}

\author{Junyi Zhang}
\affiliation{Faculty of Computational Mathematics
and Cybernetics,
Lomonosov Moscow State University,
Moscow 119991, Russia}

\author{Liangyu Luo}
\affiliation{International School, I.M. Sechenov First Moscow State Medical University,
Moscow 119048, Russia}

\date{December 10, 2026}

\begin{abstract}
Finite observations of extreme-mass-ratio inspirals
preserve coherence between nearly degenerate
gravitational-wave harmonics.
We derive exact coherence bounds and separate physical
harmonic interference from shared-parameter projection
via a controlled orthogonal-voice construction.
A second-order manifold expansion isolates signal
nonlinearity from template curvature, verified
asymptotically to $0.11\%\text{--}2.0\%$.
Full numerical \texttt{FastEMRIWaveforms} Teukolsky
validations confirm separable, directionally opposite
corrections to LISA dissipative identifiability.
\end{abstract}

\maketitle

\prlsec{Introduction}How long must the Laser Interferometer Space Antenna
(LISA) observe an extreme-mass-ratio inspiral (EMRI) to distinguish a
change in dissipation from a change in the binary parameters?
An EMRI can accumulate $10^4$--$10^5$ cycles in the LISA
band~\cite{BarackCutler2004,Babak2017,Colpi2024LISA}, yet two of its
harmonics can remain coherent over a short observation. Even resolved
harmonics are coupled when a single set of masses, spin, and orbital
elements must fit them all~\cite{Hughes2021,Speri2026SingleHarmonic}.
These effects enter the same residual and can be difficult to
distinguish in tests of dissipative dynamics~\cite{BarackPound2019,Wu2026CQG}.

We define $T_{\rm crit}$ as the first observation duration at which
the residual signal-to-noise ratio (SNR) reaches $\rho_{\rm th}=3$.
Two comparisons isolate the origin of a shift in this time. In the
first, we remove the overlap between harmonics while retaining their
common fit. In the second, we compare a linear fit with a nonlinear
refit of the same event. We use adiabatic Kerr waveforms and the
LISA norm~\cite{RobsonCornishLiu2019,CutlerVallisneri2007}
$\|h\|^2=4\int_0^\infty |\tilde h(f)|^2/S_n(f)\,df$, where $S_n$
is the one-sided noise spectral density.

\begin{figure*}[t]
\centering
\includegraphics[width=\textwidth]{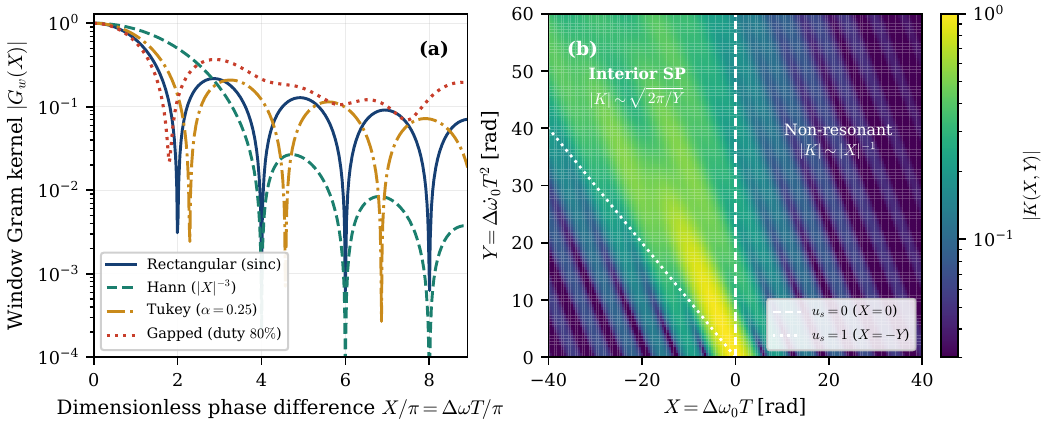}
\caption{Finite-time coherence kernels. (a) The overlap of stationary
voices depends on the accumulated phase $X=\Delta\omega T$. Gaps
restore sidelobes even at $80\%$ duty. (b) For a linear frequency
sweep the white lines enclose the region $0<u_s=-X/Y<1$ where
the beat frequency crosses zero. Far from either endpoint of the
observation, stationary phase gives $|K|\sim\sqrt{2\pi/|Y|}$.}
\label{fig:kernels}
\end{figure*}

\prlsec{Finite-time coherence}We combine all multipoles with
indices $\alpha=(m,k,n)$ into a single voice. Its angular frequency is
$\omega_\alpha=(m\Omega_\phi+k\Omega_\theta+n\Omega_r)/M$
in geometric units~\cite{Schmidt2002,Mino2003,FujitaHikida2009}.
For nearly constant amplitudes $H_\alpha$ and frequencies, a
nonnegative window $w(t)$ weights each interference term by
\begin{equation}
 G_{\alpha\beta}=
 \frac{\int_0^T w(t)e^{-i(\omega_\alpha-\omega_\beta)t}\,dt}
      {\int_0^T w(t)\,dt}.
 \label{eq:gram}
\end{equation}
At exact degeneracy $G_{\alpha\beta}=1$ for every window.
Away from degeneracy a Hann taper suppresses sidelobes but
broadens the central lobe [Fig.~\ref{fig:kernels}(a)].
Let $\delta_Q$ be the fractional change in window-averaged power
relative to the incoherent sum $\sum_\alpha |H_\alpha|^2$.
Summing the magnitudes of all interference terms bounds
$|\delta_Q|$ by $\mathcal C_w$. Since the fractional change in
root-mean-square strain is $\delta_{\rm rms}=\sqrt{1+\delta_Q}-1$,
\begin{equation}
 |\delta_{\rm rms}|\le 1-\sqrt{1-\mathcal C_w},\qquad
 \mathcal C_w=
 \frac{\sum_{\alpha\ne\beta}|H_\alpha H_\beta G_{\alpha\beta}|}
      {\sum_\alpha |H_\alpha|^2}
 \label{eq:bound}
\end{equation}
for $\mathcal C_w\le1$. Destructive interference sets this bound
because a power deficit changes the strain more than an equal
power excess.

Even if the orbital elements barely drift, a frequency sweep can
change the beat phase appreciably~\cite{HindererFlanagan2008}.
For a rectangular window and a linear sweep, the overlap becomes
\begin{equation}
 K(X,Y)=\int_0^1 e^{-i(Xu+Yu^2/2)}\,du,
 \label{eq:sweep}
\end{equation}
where $X=\Delta\omega_0T$ and $Y=\Delta\dot\omega_0T^2$.
At $Y=40$, changing $X$ from $20$ to $-20$ brings the beat
frequency through zero at mid-observation, raising $|K|$ from
$0.0622$ to $0.3195$ [Fig.~\ref{fig:kernels}(b)].

\begin{figure*}[t]
\centering
\includegraphics[width=\textwidth]{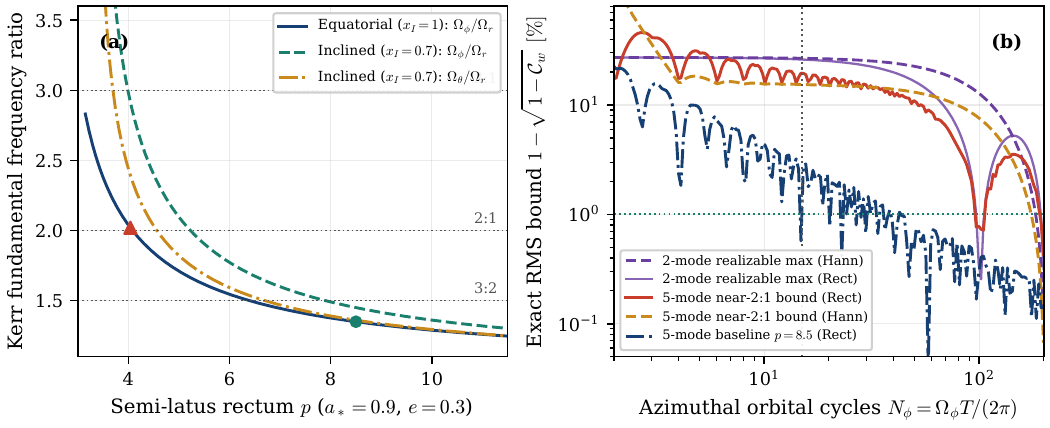}
\caption{Near-degenerate Kerr harmonics at $a_*=0.9$ and $e=0.3$.
(a) The triangle marks the near-$2{:}1$ equatorial orbit at $p=4.0401$,
and the circle marks the resolved orbit at $p=8.5$.
(b) The two-voice curves show the maximum attainable $|\delta_{\rm rms}|$
for an amplitude ratio of $0.25$. The five-voice curves show the upper
bound from Eq.~\eqref{eq:bound}. At 30 azimuthal cycles, the Hann
window increases the two-voice maximum while slightly reducing
the five-voice bound for the near-$2{:}1$ orbit.}
\label{fig:kerr}
\end{figure*}

On the equatorial orbit with $\Omega_\phi/\Omega_r=2.0200$
[Fig.~\ref{fig:kerr}(a)], the $(m,n)=(2,0)$ and $(3,-2)$ voices
accumulate just $1.864$ radians of relative phase in 30 azimuthal
cycles. The pair lies inside the central lobe. Replacing a rectangular
window with a Hann taper raises $|G|$ from $0.8613$ to $0.9445$.
For an amplitude ratio of $0.25$, the maximum $|\delta_{\rm rms}|$
rises from $22.89\%$ to $25.47\%$ [Fig.~\ref{fig:kerr}(b)].
With more voices, shared orbital phases constrain which pairs
can interfere destructively at once.

\prlsec{A control for interference}Strain coherence alone does not
determine detectability. For example, consider two orthonormal
perturbations $v_1$ and $v_2$ and a template tangent $v_1+v_2$.
Projection removes their sum completely, although each projected
voice has squared norm $1/2$. The cancellation arises entirely
from the shared fit.

Let $\epsilon v_\alpha$ be the
first-order change in voice $h_\alpha$ due to a fractional flux
perturbation. A shift $\epsilon a^i$ in the fitted parameters leaves
$r_\alpha(a)=v_\alpha-a^i\partial_i h_\alpha$ per unit $\epsilon$.
The two linear fits minimize
\begin{align}
 \rho_{\rm full}^2&=\epsilon^2\min_a
     \Big\|\sum_\alpha r_\alpha(a)\Big\|^2,\notag\\
 \rho_{\rm orth}^2&=\epsilon^2\min_a
     \sum_\alpha\|r_\alpha(a)\|^2 .
 \label{eq:fits}
\end{align}
Both fits use one $a$ for all voices. Only the coherent fit
retains cross terms between voices.

We fit the masses $M$ and $\mu$, spin $a_*$, initial semilatus
rectum $p_0$ and eccentricity $e_0$, two orbital phases, and
luminosity distance $D_L$.

We evaluate Eq.~\eqref{eq:fits} with numerical Teukolsky fluxes and
amplitudes from \texttt{FastEMRIWaveforms} (FEW)~\cite{Teukolsky1973,Katz2021,Speri2024,ChapmanBird2025}.
For an equatorial inspiral with $M=10^7M_\odot$, $\mu=10^3M_\odot$,
$a_*=0.9$, $p_0=4.0401$, and $e_0=0.3$,
$\Omega_\phi/\Omega_r=2.0200$. Many pairs $(m,n)$ and
$(m+1,n-2)$ then share the same slow beat. For a transition whose
time and width scale with $T$, we hold
$\epsilon\rho_B=32.03$ fixed, where $\rho_B$ is the baseline SNR.
Interference delays the first crossing from $1.016$ to $1.321$
days ($30.0\%$). Both fits remain above threshold thereafter.
The ratio
$\mathcal R_{\rm FT}=T_{\rm crit}^{\rm full}/T_{\rm crit}^{\rm orth}$
reaches $1.300$ at 199 voices, a change of less than $0.09\%$
from 176 voices.
For the resolved orbit at $p_0=8.5$, $\rho_{\rm full}/\rho_{\rm orth}$
lies between $0.996$ and $0.999$ after 300 azimuthal cycles.

The fit removes $83.8\%$ of the perturbation norm in the near-$2{:}1$
case. Consequently, a $6.53\%$ error in the linearized waveform
at $\epsilon=0.05$ becomes a $35.5\%$ error in the projected
residual. At $\epsilon=10^{-3}$ and the same $\epsilon\rho_B$,
the projected errors fall to $0.71\%$ and $0.77\%$ for the
coherent and orthogonal fits, respectively.

\prlsec{Curvature of the template family}A nonlinear fit can change
the threshold even when individual voices are resolved.
Write $h_{\rm true}=h_0+\epsilon v+\epsilon^2 w/2+O(\epsilon^3)$
with $v=\sum_\alpha v_\alpha$
and denote projection normal to the template tangent space by
$\perp$~\cite{Vallisneri2008}. The finite-displacement tangent
residual $\rho_{\rm tan}=\|(h_{\rm true}-h_0)_\perp\|$ retains the
second-order signal response $w$. The nonlinear residual
$\rho_{\rm NL}=\min_\theta\|h_{\rm true}-h(\theta)\|$ also
depends on the curvature of the templates. At a smooth local
minimum with a full-rank Jacobian, the signal response cancels
from the difference at cubic order,
\begin{align}
 \rho_{\rm NL}^2-\rho_{\rm tan}^2
    &=-\epsilon^3\mathcal S_{\rm curv}+O(\epsilon^4),\notag\\
 \mathcal S_{\rm curv}
    &=(v_\perp|(\partial_i\partial_jh)_\perp a^ia^j).
 \label{eq:Scurv}
\end{align}
Here $a$ minimizes the coherent linear residual.
Dividing the difference by $\epsilon^3$ and averaging over
$\pm\epsilon$ removes the quartic contribution. The resulting
quotient agrees with $-\mathcal S_{\rm curv}$ to
$0.11\%$--$0.93\%$ for a step and $1.26\%$--$2.06\%$ for a bump.
At $\epsilon=10^{-3}$ the step already
gives a difference of $-47.4$ instead of the cubic prediction
$+1.87$. We therefore refit finite perturbations directly.

\prlsec{A transition at fixed radius}We multiply both the energy and
angular momentum fluxes by $1+\delta_{\rm diss}(p)$, with
\begin{equation}
 \delta_{\rm diss}(p)=\frac{\epsilon}{2}
 \left[1+\tanh\!\left(\frac{p_*-p}{\Delta p}\right)\right].
 \label{eq:orb_step}
\end{equation}
For $M=10^6M_\odot$, $\mu=10M_\odot$, $a_*=0.9$, $p_0=8.5$,
and $e_0=0.3$, we fix $p_*=8.27$, $\Delta p=0.025$, and
$\epsilon=3\times10^{-3}$. The orbit crosses $p_*$ at about
$0.20$ yr~\cite{Wu2026CQG}. In the calibrated model at
$\rho_B=30$, summing the projected powers of individual voices
gives $T_{\rm crit}=0.252$ yr. Retaining their cross terms after
the common projection raises this to $0.407$ yr. Nonlinear
refitting brings it forward to $0.285$ yr. The same ordering holds at
fixed distance $D_L=1\,\mathrm{Gpc}$, where $\rho_B$ grows with $T$.
The corresponding 32-voice FEW times are $0.229$, $0.249$, and
$0.214$ yr. The refit thus advances the FEW crossing by $13.9\%$
relative to the coherent linear fit.

For a constant flux rescaling, changes in $\mu$ and $D_L$ absorb
the entire perturbation at adiabatic order.
For profiles whose center and width scale with $T$, refitting
instead delays the crossing by a factor of $1.48$--$2.01$.

\prlsec{Conclusion}Near the $2{:}1$ frequency ratio, interference
delays identification by $30.0\%$ relative to the orthogonal control.
For the fixed-radius event, nonlinear refitting advances it by
$13.9\%$ relative to the linear fit. These shifts cannot be
combined into a single correction. A forecast for one event
requires both comparisons on the same orbit, with the same
physical transition as the observation window grows.

\onecolumngrid
\bigskip
\twocolumngrid

% Add verified acknowledgments, data availability, and AI-use disclosure
% here as applicable before submission.
\bibliography{references}

\begin{thebibliography}{27}%
\makeatletter
\providecommand \@ifxundefined [1]{%
 \@ifx{#1\undefined}
}%
\providecommand \@ifnum [1]{%
 \ifnum #1\expandafter \@firstoftwo
 \else \expandafter \@secondoftwo
 \fi
}%
\providecommand \@ifx [1]{%
 \ifx #1\expandafter \@firstoftwo
 \else \expandafter \@secondoftwo
 \fi
}%
\providecommand \natexlab [1]{#1}%
\providecommand \enquote  [1]{``#1''}%
\providecommand \bibnamefont  [1]{#1}%
\providecommand \bibfnamefont [1]{#1}%
\providecommand \citenamefont [1]{#1}%
\providecommand \href@noop [0]{\@secondoftwo}%
\providecommand \href [0]{\begingroup \@sanitize@url \@href}%
\providecommand \@href[1]{\@@startlink{#1}\@@href}%
\providecommand \@@href[1]{\endgroup#1\@@endlink}%
\providecommand \@sanitize@url [0]{\catcode `\\12\catcode `\$12\catcode
  `\&12\catcode `\#12\catcode `\^12\catcode `\_12\catcode `\%12\relax}%
\providecommand \@@startlink[1]{}%
\providecommand \@@endlink[0]{}%
\providecommand \url  [0]{\begingroup\@sanitize@url \@url }%
\providecommand \@url [1]{\endgroup\@href {#1}{\urlprefix }}%
\providecommand \urlprefix  [0]{URL }%
\providecommand \Eprint [0]{\href }%
\providecommand \doibase [0]{https://doi.org/}%
\providecommand \selectlanguage [0]{\@gobble}%
\providecommand \bibinfo  [0]{\@secondoftwo}%
\providecommand \bibfield  [0]{\@secondoftwo}%
\providecommand \translation [1]{[#1]}%
\providecommand \BibitemOpen [0]{}%
\providecommand \bibitemStop [0]{}%
\providecommand \bibitemNoStop [0]{.\EOS\space}%
\providecommand \EOS [0]{\spacefactor3000\relax}%
\providecommand \BibitemShut  [1]{\csname bibitem#1\endcsname}%
\let\auto@bib@innerbib\@empty
%</preamble>
\bibitem [{\citenamefont {Barack}\ and\ \citenamefont
  {Cutler}(2004)}]{BarackCutler2004}%
  \BibitemOpen
  \bibfield  {author} {\bibinfo {author} {\bibfnamefont {L.}~\bibnamefont
  {Barack}}\ and\ \bibinfo {author} {\bibfnamefont {C.}~\bibnamefont
  {Cutler}},\ }\bibfield  {title} {\bibinfo {title} {{LISA} capture sources:
  Approximate waveforms, signal-to-noise ratios, and parameter estimation
  accuracy},\ }\href {https://doi.org/10.1103/PhysRevD.69.082005} {\bibfield
  {journal} {\bibinfo  {journal} {Phys. Rev. D}\ }\textbf {\bibinfo {volume}
  {69}},\ \bibinfo {pages} {082005} (\bibinfo {year} {2004})}\BibitemShut
  {NoStop}%
\bibitem [{\citenamefont {Babak}\ \emph {et~al.}(2017)\citenamefont {Babak},
  \citenamefont {Gair}, \citenamefont {Sesana}, \citenamefont {Barausse},
  \citenamefont {Sopuerta}, \citenamefont {Berry}, \citenamefont {Berti},
  \citenamefont {Amaro-Seoane}, \citenamefont {Petiteau},\ and\ \citenamefont
  {Klein}}]{Babak2017}%
  \BibitemOpen
  \bibfield  {author} {\bibinfo {author} {\bibfnamefont {S.}~\bibnamefont
  {Babak}}, \bibinfo {author} {\bibfnamefont {J.}~\bibnamefont {Gair}},
  \bibinfo {author} {\bibfnamefont {A.}~\bibnamefont {Sesana}}, \bibinfo
  {author} {\bibfnamefont {E.}~\bibnamefont {Barausse}}, \bibinfo {author}
  {\bibfnamefont {C.~F.}\ \bibnamefont {Sopuerta}}, \bibinfo {author}
  {\bibfnamefont {C.~P.~L.}\ \bibnamefont {Berry}}, \bibinfo {author}
  {\bibfnamefont {E.}~\bibnamefont {Berti}}, \bibinfo {author} {\bibfnamefont
  {P.}~\bibnamefont {Amaro-Seoane}}, \bibinfo {author} {\bibfnamefont
  {A.}~\bibnamefont {Petiteau}},\ and\ \bibinfo {author} {\bibfnamefont
  {A.}~\bibnamefont {Klein}},\ }\bibfield  {title} {\bibinfo {title} {Science
  with the space-based interferometer {LISA}. {V}. extreme mass-ratio
  inspirals},\ }\href {https://doi.org/10.1103/PhysRevD.95.103012} {\bibfield
  {journal} {\bibinfo  {journal} {Phys. Rev. D}\ }\textbf {\bibinfo {volume}
  {95}},\ \bibinfo {pages} {103012} (\bibinfo {year} {2017})}\BibitemShut
  {NoStop}%
\bibitem [{\citenamefont {Colpi}\ \emph {et~al.}(2024)\citenamefont {Colpi},
  \citenamefont {Danzmann}, \citenamefont {Hewitson} \emph
  {et~al.}}]{Colpi2024LISA}%
  \BibitemOpen
  \bibfield  {author} {\bibinfo {author} {\bibfnamefont {M.}~\bibnamefont
  {Colpi}}, \bibinfo {author} {\bibfnamefont {K.}~\bibnamefont {Danzmann}},
  \bibinfo {author} {\bibfnamefont {M.}~\bibnamefont {Hewitson}}, \emph
  {et~al.},\ }\href@noop {} {\bibinfo {title} {{LISA} definition study report}}
  (\bibinfo {year} {2024}),\ \bibinfo {note} {eSA-SCI-DIR-RP-002},\ \Eprint
  {https://arxiv.org/abs/2402.07571} {arXiv:2402.07571 [astro-ph.CO]}
  \BibitemShut {NoStop}%
\bibitem [{\citenamefont {Hughes}\ \emph {et~al.}(2021)\citenamefont {Hughes},
  \citenamefont {Warburton}, \citenamefont {Khanna}, \citenamefont {Chua},\
  and\ \citenamefont {Katz}}]{Hughes2021}%
  \BibitemOpen
  \bibfield  {author} {\bibinfo {author} {\bibfnamefont {S.~A.}\ \bibnamefont
  {Hughes}}, \bibinfo {author} {\bibfnamefont {N.}~\bibnamefont {Warburton}},
  \bibinfo {author} {\bibfnamefont {G.}~\bibnamefont {Khanna}}, \bibinfo
  {author} {\bibfnamefont {A.~J.~K.}\ \bibnamefont {Chua}},\ and\ \bibinfo
  {author} {\bibfnamefont {M.~L.}\ \bibnamefont {Katz}},\ }\bibfield  {title}
  {\bibinfo {title} {Adiabatic waveforms for extreme mass-ratio inspirals via
  multivoice decomposition in time and frequency},\ }\href
  {https://doi.org/10.1103/PhysRevD.103.104014} {\bibfield  {journal} {\bibinfo
   {journal} {Phys. Rev. D}\ }\textbf {\bibinfo {volume} {103}},\ \bibinfo
  {pages} {104014} (\bibinfo {year} {2021})}\BibitemShut {NoStop}%
\bibitem [{\citenamefont {Speri}\ \emph {et~al.}(2026)\citenamefont {Speri},
  \citenamefont {Tenorio}, \citenamefont {Chapman-Bird},\ and\ \citenamefont
  {Gerosa}}]{Speri2026SingleHarmonic}%
  \BibitemOpen
  \bibfield  {author} {\bibinfo {author} {\bibfnamefont {L.}~\bibnamefont
  {Speri}}, \bibinfo {author} {\bibfnamefont {R.}~\bibnamefont {Tenorio}},
  \bibinfo {author} {\bibfnamefont {C.}~\bibnamefont {Chapman-Bird}},\ and\
  \bibinfo {author} {\bibfnamefont {D.}~\bibnamefont {Gerosa}},\ }\bibfield
  {title} {\bibinfo {title} {Single-harmonic search for extreme mass-ratio
  inspirals},\ }\bibfield  {journal} {\bibinfo  {journal} {Phys. Rev. D}\
  }\href {https://doi.org/10.1103/dh3j-ksfl} {10.1103/dh3j-ksfl} (\bibinfo
  {year} {2026}),\ \bibinfo {note} {arXiv:2510.20891}\BibitemShut {NoStop}%
\bibitem [{\citenamefont {Barack}\ and\ \citenamefont
  {Pound}(2019)}]{BarackPound2019}%
  \BibitemOpen
  \bibfield  {author} {\bibinfo {author} {\bibfnamefont {L.}~\bibnamefont
  {Barack}}\ and\ \bibinfo {author} {\bibfnamefont {A.}~\bibnamefont {Pound}},\
  }\bibfield  {title} {\bibinfo {title} {Self-force and radiation reaction in
  general relativity},\ }\href {https://doi.org/10.1088/1361-6633/aae552}
  {\bibfield  {journal} {\bibinfo  {journal} {Rep. Prog. Phys.}\ }\textbf
  {\bibinfo {volume} {82}},\ \bibinfo {pages} {016904} (\bibinfo {year}
  {2019})}\BibitemShut {NoStop}%
\bibitem [{\citenamefont {Wu}\ \emph {et~al.}(2026)\citenamefont {Wu},
  \citenamefont {Luo}, \citenamefont {Yang}, \citenamefont {Ma},\ and\
  \citenamefont {Shi}}]{Wu2026CQG}%
  \BibitemOpen
  \bibfield  {author} {\bibinfo {author} {\bibfnamefont {J.}~\bibnamefont
  {Wu}}, \bibinfo {author} {\bibfnamefont {L.}~\bibnamefont {Luo}}, \bibinfo
  {author} {\bibfnamefont {J.}~\bibnamefont {Yang}}, \bibinfo {author}
  {\bibfnamefont {H.}~\bibnamefont {Ma}},\ and\ \bibinfo {author}
  {\bibfnamefont {J.}~\bibnamefont {Shi}},\ }\bibfield  {title} {\bibinfo
  {title} {Detector-weighted signatures of localized dissipative transitions in
  {Kerr} {EMRIs}},\ }\bibfield  {journal} {\bibinfo  {journal} {Class. Quantum
  Grav.}\ }\textbf {\bibinfo {volume} {43}},\ \href
  {https://doi.org/10.1088/1361-6382/ae9e7c} {10.1088/1361-6382/ae9e7c}
  (\bibinfo {year} {2026})\BibitemShut {NoStop}%
\bibitem [{\citenamefont {Robson}\ \emph {et~al.}(2019)\citenamefont {Robson},
  \citenamefont {Cornish},\ and\ \citenamefont {Liu}}]{RobsonCornishLiu2019}%
  \BibitemOpen
  \bibfield  {author} {\bibinfo {author} {\bibfnamefont {T.}~\bibnamefont
  {Robson}}, \bibinfo {author} {\bibfnamefont {N.~J.}\ \bibnamefont
  {Cornish}},\ and\ \bibinfo {author} {\bibfnamefont {C.}~\bibnamefont {Liu}},\
  }\bibfield  {title} {\bibinfo {title} {The construction and use of {LISA}
  sensitivity curves},\ }\href {https://doi.org/10.1088/1361-6382/ab1101}
  {\bibfield  {journal} {\bibinfo  {journal} {Class. Quantum Grav.}\ }\textbf
  {\bibinfo {volume} {36}},\ \bibinfo {pages} {105011} (\bibinfo {year}
  {2019})}\BibitemShut {NoStop}%
\bibitem [{\citenamefont {Cutler}\ and\ \citenamefont
  {Vallisneri}(2007)}]{CutlerVallisneri2007}%
  \BibitemOpen
  \bibfield  {author} {\bibinfo {author} {\bibfnamefont {C.}~\bibnamefont
  {Cutler}}\ and\ \bibinfo {author} {\bibfnamefont {M.}~\bibnamefont
  {Vallisneri}},\ }\bibfield  {title} {\bibinfo {title} {{LISA} detections of
  massive black hole inspirals: Parameter extraction errors due to inaccurate
  template waveforms},\ }\href {https://doi.org/10.1103/PhysRevD.76.104018}
  {\bibfield  {journal} {\bibinfo  {journal} {Phys. Rev. D}\ }\textbf {\bibinfo
  {volume} {76}},\ \bibinfo {pages} {104018} (\bibinfo {year}
  {2007})}\BibitemShut {NoStop}%
\bibitem [{\citenamefont {Schmidt}(2002)}]{Schmidt2002}%
  \BibitemOpen
  \bibfield  {author} {\bibinfo {author} {\bibfnamefont {W.}~\bibnamefont
  {Schmidt}},\ }\bibfield  {title} {\bibinfo {title} {Celestial mechanics in
  {Kerr} spacetime},\ }\href {https://doi.org/10.1088/0264-9381/19/10/314}
  {\bibfield  {journal} {\bibinfo  {journal} {Class. Quantum Grav.}\ }\textbf
  {\bibinfo {volume} {19}},\ \bibinfo {pages} {2743} (\bibinfo {year}
  {2002})}\BibitemShut {NoStop}%
\bibitem [{\citenamefont {Mino}(2003)}]{Mino2003}%
  \BibitemOpen
  \bibfield  {author} {\bibinfo {author} {\bibfnamefont {Y.}~\bibnamefont
  {Mino}},\ }\bibfield  {title} {\bibinfo {title} {Perturbative approach to an
  orbital evolution around a supermassive black hole},\ }\href
  {https://doi.org/10.1103/PhysRevD.67.084027} {\bibfield  {journal} {\bibinfo
  {journal} {Phys. Rev. D}\ }\textbf {\bibinfo {volume} {67}},\ \bibinfo
  {pages} {084027} (\bibinfo {year} {2003})}\BibitemShut {NoStop}%
\bibitem [{\citenamefont {Fujita}\ and\ \citenamefont
  {Hikida}(2009)}]{FujitaHikida2009}%
  \BibitemOpen
  \bibfield  {author} {\bibinfo {author} {\bibfnamefont {R.}~\bibnamefont
  {Fujita}}\ and\ \bibinfo {author} {\bibfnamefont {W.}~\bibnamefont
  {Hikida}},\ }\bibfield  {title} {\bibinfo {title} {Analytical solutions of
  bound timelike geodesic orbits in {Kerr} spacetime},\ }\href
  {https://doi.org/10.1088/0264-9381/26/13/135002} {\bibfield  {journal}
  {\bibinfo  {journal} {Class. Quantum Grav.}\ }\textbf {\bibinfo {volume}
  {26}},\ \bibinfo {pages} {135002} (\bibinfo {year} {2009})}\BibitemShut
  {NoStop}%
\bibitem [{\citenamefont {Hinderer}\ and\ \citenamefont
  {Flanagan}(2008)}]{HindererFlanagan2008}%
  \BibitemOpen
  \bibfield  {author} {\bibinfo {author} {\bibfnamefont {T.}~\bibnamefont
  {Hinderer}}\ and\ \bibinfo {author} {\bibfnamefont {{\'E}.~{\'E}.}\
  \bibnamefont {Flanagan}},\ }\bibfield  {title} {\bibinfo {title}
  {Two-timescale analysis of extreme mass ratio inspirals in {Kerr} spacetime:
  Orbital motion},\ }\href {https://doi.org/10.1103/PhysRevD.78.064028}
  {\bibfield  {journal} {\bibinfo  {journal} {Phys. Rev. D}\ }\textbf {\bibinfo
  {volume} {78}},\ \bibinfo {pages} {064028} (\bibinfo {year}
  {2008})}\BibitemShut {NoStop}%
\bibitem [{\citenamefont {Teukolsky}(1973)}]{Teukolsky1973}%
  \BibitemOpen
  \bibfield  {author} {\bibinfo {author} {\bibfnamefont {S.~A.}\ \bibnamefont
  {Teukolsky}},\ }\bibfield  {title} {\bibinfo {title} {Perturbations of a
  rotating black hole. {I}. fundamental equations for gravitational,
  electromagnetic, and neutrino-field perturbations},\ }\href
  {https://doi.org/10.1086/152444} {\bibfield  {journal} {\bibinfo  {journal}
  {Astrophys. J.}\ }\textbf {\bibinfo {volume} {185}},\ \bibinfo {pages} {635}
  (\bibinfo {year} {1973})}\BibitemShut {NoStop}%
\bibitem [{\citenamefont {Katz}\ \emph {et~al.}(2021)\citenamefont {Katz},
  \citenamefont {Chua}, \citenamefont {Speri}, \citenamefont {Warburton},\ and\
  \citenamefont {Hughes}}]{Katz2021}%
  \BibitemOpen
  \bibfield  {author} {\bibinfo {author} {\bibfnamefont {M.~L.}\ \bibnamefont
  {Katz}}, \bibinfo {author} {\bibfnamefont {A.~J.~K.}\ \bibnamefont {Chua}},
  \bibinfo {author} {\bibfnamefont {L.}~\bibnamefont {Speri}}, \bibinfo
  {author} {\bibfnamefont {N.}~\bibnamefont {Warburton}},\ and\ \bibinfo
  {author} {\bibfnamefont {S.~A.}\ \bibnamefont {Hughes}},\ }\bibfield  {title}
  {\bibinfo {title} {Fast extreme-mass-ratio-inspiral waveforms: New tools for
  millihertz gravitational-wave data analysis},\ }\href
  {https://doi.org/10.1103/PhysRevD.104.064047} {\bibfield  {journal} {\bibinfo
   {journal} {Phys. Rev. D}\ }\textbf {\bibinfo {volume} {104}},\ \bibinfo
  {pages} {064047} (\bibinfo {year} {2021})}\BibitemShut {NoStop}%
\bibitem [{\citenamefont {Speri}\ \emph {et~al.}(2024)\citenamefont {Speri},
  \citenamefont {Katz}, \citenamefont {Chua}, \citenamefont {Hughes},
  \citenamefont {Warburton}, \citenamefont {Thompson}, \citenamefont
  {Chapman-Bird},\ and\ \citenamefont {Gair}}]{Speri2024}%
  \BibitemOpen
  \bibfield  {author} {\bibinfo {author} {\bibfnamefont {L.}~\bibnamefont
  {Speri}}, \bibinfo {author} {\bibfnamefont {M.~L.}\ \bibnamefont {Katz}},
  \bibinfo {author} {\bibfnamefont {A.~J.~K.}\ \bibnamefont {Chua}}, \bibinfo
  {author} {\bibfnamefont {S.~A.}\ \bibnamefont {Hughes}}, \bibinfo {author}
  {\bibfnamefont {N.}~\bibnamefont {Warburton}}, \bibinfo {author}
  {\bibfnamefont {J.~E.}\ \bibnamefont {Thompson}}, \bibinfo {author}
  {\bibfnamefont {C.~E.~A.}\ \bibnamefont {Chapman-Bird}},\ and\ \bibinfo
  {author} {\bibfnamefont {J.~R.}\ \bibnamefont {Gair}},\ }\bibfield  {title}
  {\bibinfo {title} {Fast and {Fourier}: Extreme mass ratio inspiral waveforms
  in the frequency domain},\ }\href {https://doi.org/10.3389/fams.2023.1266739}
  {\bibfield  {journal} {\bibinfo  {journal} {Front. Appl. Math. Stat.}\
  }\textbf {\bibinfo {volume} {9}},\ \bibinfo {pages} {1266739} (\bibinfo
  {year} {2024})}\BibitemShut {NoStop}%
\bibitem [{\citenamefont {Chapman-Bird}\ \emph {et~al.}(2025)\citenamefont
  {Chapman-Bird}, \citenamefont {Speri}, \citenamefont {Nasipak}, \citenamefont
  {Burke}, \citenamefont {Katz} \emph {et~al.}}]{ChapmanBird2025}%
  \BibitemOpen
  \bibfield  {author} {\bibinfo {author} {\bibfnamefont {C.~E.~A.}\
  \bibnamefont {Chapman-Bird}}, \bibinfo {author} {\bibfnamefont
  {L.}~\bibnamefont {Speri}}, \bibinfo {author} {\bibfnamefont
  {Z.}~\bibnamefont {Nasipak}}, \bibinfo {author} {\bibfnamefont
  {O.}~\bibnamefont {Burke}}, \bibinfo {author} {\bibfnamefont {M.~L.}\
  \bibnamefont {Katz}}, \emph {et~al.},\ }\bibfield  {title} {\bibinfo {title}
  {Efficient waveforms for asymmetric-mass eccentric equatorial inspirals into
  rapidly spinning black holes},\ }\href {https://doi.org/10.1103/scbp-75pf}
  {\bibfield  {journal} {\bibinfo  {journal} {Phys. Rev. D}\ }\textbf {\bibinfo
  {volume} {112}},\ \bibinfo {pages} {104023} (\bibinfo {year}
  {2025})}\BibitemShut {NoStop}%
\bibitem [{\citenamefont {Vallisneri}(2008)}]{Vallisneri2008}%
  \BibitemOpen
  \bibfield  {author} {\bibinfo {author} {\bibfnamefont {M.}~\bibnamefont
  {Vallisneri}},\ }\bibfield  {title} {\bibinfo {title} {Use and abuse of the
  {Fisher} information matrix in the assessment of gravitational-wave
  parameter-estimation prospects},\ }\href
  {https://doi.org/10.1103/PhysRevD.77.042001} {\bibfield  {journal} {\bibinfo
  {journal} {Phys. Rev. D}\ }\textbf {\bibinfo {volume} {77}},\ \bibinfo
  {pages} {042001} (\bibinfo {year} {2008})}\BibitemShut {NoStop}%
\bibitem [{\citenamefont {Flanagan}\ and\ \citenamefont
  {Hinderer}(2012)}]{FlanaganHinderer2012}%
  \BibitemOpen
  \bibfield  {author} {\bibinfo {author} {\bibfnamefont {{\'E}.~{\'E}.}\
  \bibnamefont {Flanagan}}\ and\ \bibinfo {author} {\bibfnamefont
  {T.}~\bibnamefont {Hinderer}},\ }\bibfield  {title} {\bibinfo {title}
  {Transient resonances in the inspirals of point particles into black holes},\
  }\href {https://doi.org/10.1103/PhysRevLett.109.071102} {\bibfield  {journal}
  {\bibinfo  {journal} {Phys. Rev. Lett.}\ }\textbf {\bibinfo {volume} {109}},\
  \bibinfo {pages} {071102} (\bibinfo {year} {2012})}\BibitemShut {NoStop}%
\bibitem [{\citenamefont {Berry}\ \emph {et~al.}(2016)\citenamefont {Berry},
  \citenamefont {Cole}, \citenamefont {Ca{\~n}izares},\ and\ \citenamefont
  {Gair}}]{Berry2016}%
  \BibitemOpen
  \bibfield  {author} {\bibinfo {author} {\bibfnamefont {C.~P.~L.}\
  \bibnamefont {Berry}}, \bibinfo {author} {\bibfnamefont {R.~H.}\ \bibnamefont
  {Cole}}, \bibinfo {author} {\bibfnamefont {P.}~\bibnamefont
  {Ca{\~n}izares}},\ and\ \bibinfo {author} {\bibfnamefont {J.~R.}\
  \bibnamefont {Gair}},\ }\bibfield  {title} {\bibinfo {title} {Importance of
  transient resonances in extreme-mass-ratio inspirals},\ }\href
  {https://doi.org/10.1103/PhysRevD.94.124042} {\bibfield  {journal} {\bibinfo
  {journal} {Phys. Rev. D}\ }\textbf {\bibinfo {volume} {94}},\ \bibinfo
  {pages} {124042} (\bibinfo {year} {2016})}\BibitemShut {NoStop}%
\bibitem [{\citenamefont {Speri}\ and\ \citenamefont
  {Gair}(2021)}]{SperiGair2021}%
  \BibitemOpen
  \bibfield  {author} {\bibinfo {author} {\bibfnamefont {L.}~\bibnamefont
  {Speri}}\ and\ \bibinfo {author} {\bibfnamefont {J.~R.}\ \bibnamefont
  {Gair}},\ }\bibfield  {title} {\bibinfo {title} {Assessing the impact of
  transient orbital resonances},\ }\href
  {https://doi.org/10.1103/PhysRevD.103.124032} {\bibfield  {journal} {\bibinfo
   {journal} {Phys. Rev. D}\ }\textbf {\bibinfo {volume} {103}},\ \bibinfo
  {pages} {124032} (\bibinfo {year} {2021})}\BibitemShut {NoStop}%
\bibitem [{\citenamefont {Xu}\ \emph {et~al.}(2026)\citenamefont {Xu},
  \citenamefont {Brito}, \citenamefont {Della~Monica}, \citenamefont
  {Vicente},\ and\ \citenamefont {Yuan}}]{Xu2026PRL}%
  \BibitemOpen
  \bibfield  {author} {\bibinfo {author} {\bibfnamefont {Q.-X.}\ \bibnamefont
  {Xu}}, \bibinfo {author} {\bibfnamefont {R.}~\bibnamefont {Brito}}, \bibinfo
  {author} {\bibfnamefont {R.}~\bibnamefont {Della~Monica}}, \bibinfo {author}
  {\bibfnamefont {R.}~\bibnamefont {Vicente}},\ and\ \bibinfo {author}
  {\bibfnamefont {C.}~\bibnamefont {Yuan}},\ }\bibfield  {title} {\bibinfo
  {title} {Resonances as signatures of scalar clouds in eccentric
  extreme-mass-ratio inspirals},\ }\href {https://doi.org/10.1103/4f66-zbcw}
  {\bibfield  {journal} {\bibinfo  {journal} {Phys. Rev. Lett.}\ }\textbf
  {\bibinfo {volume} {137}},\ \bibinfo {pages} {231401} (\bibinfo {year}
  {2026})}\BibitemShut {NoStop}%
\bibitem [{\citenamefont {Wardell}\ \emph {et~al.}(2023)\citenamefont
  {Wardell}, \citenamefont {Pound}, \citenamefont {Warburton}, \citenamefont
  {Miller}, \citenamefont {Durkan},\ and\ \citenamefont
  {Le~Tiec}}]{Wardell2023}%
  \BibitemOpen
  \bibfield  {author} {\bibinfo {author} {\bibfnamefont {B.}~\bibnamefont
  {Wardell}}, \bibinfo {author} {\bibfnamefont {A.}~\bibnamefont {Pound}},
  \bibinfo {author} {\bibfnamefont {N.}~\bibnamefont {Warburton}}, \bibinfo
  {author} {\bibfnamefont {J.}~\bibnamefont {Miller}}, \bibinfo {author}
  {\bibfnamefont {L.}~\bibnamefont {Durkan}},\ and\ \bibinfo {author}
  {\bibfnamefont {A.}~\bibnamefont {Le~Tiec}},\ }\bibfield  {title} {\bibinfo
  {title} {Gravitational waveforms for compact binaries from second-order
  self-force theory},\ }\href {https://doi.org/10.1103/PhysRevLett.130.241402}
  {\bibfield  {journal} {\bibinfo  {journal} {Phys. Rev. Lett.}\ }\textbf
  {\bibinfo {volume} {130}},\ \bibinfo {pages} {241402} (\bibinfo {year}
  {2023})}\BibitemShut {NoStop}%
\bibitem [{\citenamefont {Burke}\ \emph {et~al.}(2024)\citenamefont {Burke},
  \citenamefont {Piovano}, \citenamefont {Warburton}, \citenamefont {Lynch},
  \citenamefont {Speri}, \citenamefont {Kavanagh}, \citenamefont {Wardell},
  \citenamefont {Pound}, \citenamefont {Durkan},\ and\ \citenamefont
  {Miller}}]{Burke2024}%
  \BibitemOpen
  \bibfield  {author} {\bibinfo {author} {\bibfnamefont {O.}~\bibnamefont
  {Burke}}, \bibinfo {author} {\bibfnamefont {G.~A.}\ \bibnamefont {Piovano}},
  \bibinfo {author} {\bibfnamefont {N.}~\bibnamefont {Warburton}}, \bibinfo
  {author} {\bibfnamefont {P.}~\bibnamefont {Lynch}}, \bibinfo {author}
  {\bibfnamefont {L.}~\bibnamefont {Speri}}, \bibinfo {author} {\bibfnamefont
  {C.}~\bibnamefont {Kavanagh}}, \bibinfo {author} {\bibfnamefont
  {B.}~\bibnamefont {Wardell}}, \bibinfo {author} {\bibfnamefont
  {A.}~\bibnamefont {Pound}}, \bibinfo {author} {\bibfnamefont
  {L.}~\bibnamefont {Durkan}},\ and\ \bibinfo {author} {\bibfnamefont
  {J.}~\bibnamefont {Miller}},\ }\bibfield  {title} {\bibinfo {title}
  {Assessing the importance of first postadiabatic terms for small-mass-ratio
  binaries},\ }\href {https://doi.org/10.1103/PhysRevD.109.124048} {\bibfield
  {journal} {\bibinfo  {journal} {Phys. Rev. D}\ }\textbf {\bibinfo {volume}
  {109}},\ \bibinfo {pages} {124048} (\bibinfo {year} {2024})}\BibitemShut
  {NoStop}%
\bibitem [{\citenamefont {Mathews}\ and\ \citenamefont
  {Pound}(2025)}]{MathewsPound2025}%
  \BibitemOpen
  \bibfield  {author} {\bibinfo {author} {\bibfnamefont {J.}~\bibnamefont
  {Mathews}}\ and\ \bibinfo {author} {\bibfnamefont {A.}~\bibnamefont
  {Pound}},\ }\bibfield  {title} {\bibinfo {title} {Postadiabatic
  waveform-generation framework for asymmetric precessing binaries},\ }\href
  {https://doi.org/10.1103/rbkb-qnxv} {\bibfield  {journal} {\bibinfo
  {journal} {Phys. Rev. D}\ }\textbf {\bibinfo {volume} {112}},\ \bibinfo
  {pages} {104078} (\bibinfo {year} {2025})}\BibitemShut {NoStop}%
\bibitem [{\citenamefont {Lewis}\ \emph {et~al.}(2026)\citenamefont {Lewis},
  \citenamefont {Kakehi}, \citenamefont {Pound},\ and\ \citenamefont
  {Tanaka}}]{Lewis2026PseudoHam}%
  \BibitemOpen
  \bibfield  {author} {\bibinfo {author} {\bibfnamefont {J.}~\bibnamefont
  {Lewis}}, \bibinfo {author} {\bibfnamefont {T.}~\bibnamefont {Kakehi}},
  \bibinfo {author} {\bibfnamefont {A.}~\bibnamefont {Pound}},\ and\ \bibinfo
  {author} {\bibfnamefont {T.}~\bibnamefont {Tanaka}},\ }\bibfield  {title}
  {\bibinfo {title} {Postadiabatic dynamics and waveform generation in
  self-force theory: An invariant pseudo-{Hamiltonian} framework},\ }\href
  {https://doi.org/10.1103/jllr-kl86} {\bibfield  {journal} {\bibinfo
  {journal} {Phys. Rev. D}\ }\textbf {\bibinfo {volume} {113}},\ \bibinfo
  {pages} {064046} (\bibinfo {year} {2026})}\BibitemShut {NoStop}%
\bibitem [{\citenamefont {Rahman}\ \emph {et~al.}(2026)\citenamefont {Rahman}
  \emph {et~al.}}]{Rahman2026DM}%
  \BibitemOpen
  \bibfield  {author} {\bibinfo {author} {\bibfnamefont {M.}~\bibnamefont
  {Rahman}} \emph {et~al.},\ }\bibfield  {title} {\bibinfo {title}
  {Postadiabatic waveforms from extreme mass ratio inspirals in the presence of
  dark matter},\ }\href {https://doi.org/10.1103/76m9-rpzj} {\bibfield
  {journal} {\bibinfo  {journal} {Phys. Rev. D}\ }\textbf {\bibinfo {volume}
  {113}},\ \bibinfo {pages} {044033} (\bibinfo {year} {2026})}\BibitemShut
  {NoStop}%
\end{thebibliography}%

\onecolumngrid
\section*{End Matter}
\twocolumngrid
\appendix
\setcounter{secnumdepth}{1}

\section{Kerr voices and finite-window power}
\label{app:power}

For stellar companions ($\mu\sim1$--$100M_\odot$) around black
holes of $10^5$--$10^7M_\odot$, LISA samples the inspiral in the
millihertz band~\cite{BarackCutler2004,Babak2017}.
We use geometric units with $t_\odot=GM_\odot/c^3
=4.9254909476\times10^{-6}\,\mathrm{s}$. The Kerr frequencies
$\Omega_A=\Upsilon_A/\Gamma$ follow from separation in Mino
time~\cite{Schmidt2002,FujitaHikida2009}. The elliptic integrals
agree with 128-node Gauss--Chebyshev quadrature to
$2.35\times10^{-15}$. At adiabatic (0PA) order~\cite{Teukolsky1973,Hughes2021},
\begin{equation}
\begin{aligned}
h(t)&=\frac{\mu_{\rm red}}{D_L}\sum_{\alpha}
H_\alpha\!\left(a_*,J(\eta\tau)\right)\\
&\quad\times e^{-i\Phi_\alpha(\tau;\eta)}
+\mathcal{O}\!\left(\frac{\mu_{\rm red}\eta}{D_L}\right),
\end{aligned}
\label{eq:strain}
\end{equation}
where $\tau=t/M$, $\eta=\mu_{\rm red}/M$, $J=(p,e,x_I)$, and
$D_L$ is the luminosity distance. We sum multipoles $\ell\ge2$
coherently within each voice and merge exactly degenerate frequencies.

Normalize the window by $W_0=\int_0^T w(t)\,dt>0$. The measured
power is $Q_w=W_0^{-1}\int_0^T w(t)|h(t)|^2dt$ and its diagonal
reference is $Q_\infty=(\mu_{\rm red}/D_L)^2\sum_\gamma|H_\gamma|^2$.
Negligible action drift and negligible differential chirp require
\begin{equation}
\frac{T}{t_{\rm rr}} \ll 1, \qquad |\Delta\dot{\omega}_{\alpha\beta}| T^2 \ll 1,
\label{eq:stat_cond}
\end{equation}
where $t_{\rm rr}$ is the radiation-reaction time. Equation~\eqref{eq:gram}
then gives $\delta_Q=Q_w/Q_\infty-1$ as
\begin{equation}
\begin{aligned}
\delta_Q(T;\boldsymbol{\Phi}_0)
&=\frac{1}{\sum_\gamma |H_\gamma|^2}
\sum_{\alpha\neq\beta}H_\alpha H_\beta^*\\
&\quad\times e^{-i(\phi_\alpha-\phi_\beta)}G_{\alpha\beta}[w].
\end{aligned}
\label{eq:deltaQ}
\end{equation}
The triangle inequality gives $|\delta_Q|\le\mathcal C_w$.
Since $Q_w\ge0$, the full bound for any $\mathcal C_w\ge0$ is
\begin{equation}
\begin{aligned}
|\delta_{\rm rms}|\le\max\!\bigl\{&\sqrt{1+\mathcal{C}_w}-1,\\
&1-\sqrt{\max(0,1-\mathcal{C}_w)}\bigr\},
\end{aligned}
\label{eq:exactrms}
\end{equation}
which reduces to Eq.~\eqref{eq:bound} for $\mathcal C_w\le1$.
The linear estimate $\mathcal C_w/2$ can fail for $\delta_Q<0$.

The phases $\phi_\alpha=\boldsymbol\alpha\cdot\boldsymbol\Phi_0$
share the same initial orbital angles. Group the terms of
Eq.~\eqref{eq:deltaQ} by $\boldsymbol d=\boldsymbol\alpha-\boldsymbol\beta$
and set $B_{\boldsymbol d}=\sum_{\alpha-\beta=\boldsymbol d}
H_\alpha H_\beta^*G_{\alpha\beta}/\sum_\gamma|H_\gamma|^2$.
Uniform angles on $[0,2\pi)^D$ give
\begin{equation}
\mathrm{Var}_{\boldsymbol{\Phi}_0}(\delta_Q) = \sum_{\boldsymbol{d}\neq\mathbf{0}} |B_{\boldsymbol{d}}|^2
\label{eq:corrvar}
\end{equation}
by Fourier orthogonality. The variance agreed to $0.15\%$ in
$2.5\times10^4$ equatorial phase draws, with no bound violations.

\section{Stationary and chirping kernels}
\label{app:kernels}

Let $\operatorname{sinc}(x)=\sin(\pi x)/(\pi x)$ and
$X=(\omega_\alpha-\omega_\beta)T$. Direct integration gives
\begin{align}
 G_{\rm rect}&=e^{-iX/2}\operatorname{sinc}(X/2\pi),\notag\\
 G_{\rm Hann}&=G_{\rm rect}/[1-(X/2\pi)^2],\notag\\
 G_{\rm Tukey}&=\frac{e^{-iX/2}}{1-\alpha/2}
 \frac{\sin(X/2)+\sin[(1-\alpha)X/2]}{X[1-(\alpha X/2\pi)^2]} ,
 \label{eq:tukey_kernel}
\end{align}
with $0<\alpha<1$ and removable singularities taken by continuity.
For $K$ live intervals $[a_j,b_j]$ in $u=t/T$, put
$\Delta_j=b_j-a_j$, $\bar u_j=(a_j+b_j)/2$, and $D=\sum_j\Delta_j$.
The gapped kernel is
\begin{equation}
 G_{\rm gap}=\frac1D\sum_{j=1}^K\Delta_j e^{-iX\bar u_j}
 \operatorname{sinc}\!\left(\frac{X\Delta_j}{2\pi}\right).
 \label{eq:gapped_kernel}
\end{equation}
The kernels in Fig.~\ref{fig:kernels}(a) agree with quadrature to
$3.34\times10^{-16}$.

The differential chirp can reach $|Y|\gtrsim1$ at
$T/M\gtrsim\eta^{-1/2}$ even for $T\ll t_{\rm rr}$~\cite{HindererFlanagan2008,BarackPound2019}.
Completing the square in Eq.~\eqref{eq:sweep} for $Y\ne0$ yields
\begin{equation}
\begin{aligned}
K(X,Y)&=\sqrt{\frac{\pi}{|Y|}}e^{iX^2/(2Y)}\\
&\quad\times\bigl\{C(v_1)-C(v_0)\\
&\qquad-i\sigma[S(v_1)-S(v_0)]\bigr\},
\end{aligned}
\label{eq:fresnel}
\end{equation}
where $C,S$ are Fresnel integrals, $\sigma=\mathrm{sgn}(Y)$,
$v_0=\sqrt{|Y|/\pi}\,X/Y$, and $v_1=v_0+\sqrt{|Y|/\pi}$.
The result agrees with quadrature to $6.21\times10^{-12}$. The
remainder from amplitude evolution and higher phase derivatives obeys
\begin{align}
 |K_{\rm full}-K|&\le A_{\alpha\beta}+W_{\max}/24,\notag\\
 A_{\alpha\beta}&=\sup_u\left|\frac{H_\alpha(u)H_\beta^*(u)}
 {H_\alpha(0)H_\beta^*(0)}-1\right|,
\end{align}
where $W_{\max}=T^3\sup_t|\Delta\ddot\omega(t)|$.

For $\sqrt{|Y|}\min(u_s,1-u_s)\gg1$, stationary phase gives
$|K|\sim\sqrt{2\pi/|Y|}\propto\eta^{-1/2}M/T$
[Fig.~\ref{fig:kernels}(b)]. At $Y=40$ the crossing enhances
$|K(-20,Y)|$ by a factor of $5.14$ over $|K(20,Y)|$.
This kinematic crossing is distinct from a dynamical $r$--$\theta$
resonance~\cite{FlanaganHinderer2012,Berry2016,SperiGair2021,Xu2026PRL}.

\section{Near-degeneracies in Kerr orbits}
\label{app:kerr}

Figure~\ref{fig:kerr}(a) shows low-order frequency ratios
($3{:}2$, $2{:}1$, $3{:}1$) for equatorial ($x_I=1$) and inclined
($x_I=0.7$) orbits. At $p=8.5$, increasing $a_*$ from $0.3$ to
$0.99$ lowers the equatorial $\Omega_\phi/\Omega_r$ from $1.615$
to $1.323$. At $p=4.0401$ and $a_*=0.9$, the beat frequency is
$(\Omega_\phi-2\Omega_r)/M=0.0099\,\Omega_\phi/M$.

For $r=|H_{3,-2}/H_{2,0}|=0.25$ the two-voice maximum in
Fig.~\ref{fig:kerr}(b) follows from $\mathcal C_w^{(2)}=2r|G_w|/(1+r^2)$.
At 30 cycles the five-voice median over $10^4$ equatorial phases
is $8.85\%$ (rectangular) or $9.73\%$ (Hann), below the corresponding
bounds of $14.76\%$ and $14.66\%$.

For this orbit we combine the radial Teukolsky amplitudes with
spin-weighted spherical harmonics,
\begin{equation}
 H_{mn}=\sum_\ell A_{\ell mn}\,{}_{-2}Y_{\ell m}
 (\theta_{\rm obs},\phi_{\rm obs}).
\end{equation}
We use 6993 modes through $\ell=10$ from the FEW v2.0.0
amplitude interpolator with a power cutoff of
$\varepsilon_{\rm mode}=10^{-4}$. At $\theta_{\rm obs}=30^\circ$,
$60^\circ$, and $90^\circ$, respectively, $r=0.190$, $0.334$, and
$0.392$ for 44, 92, and 116 voices. Hann tapering raises the
median $|\delta_{\rm rms}|$ from $0.44\%$ to $0.54\%$, $0.60\%$
to $0.66\%$, and $0.35\%$ to $0.41\%$. Phase cancellation keeps
the sampled departures ($0.4\%$--$1.6\%$) well below the bounds
($19.2\%$--$62.3\%$).

\begin{figure*}[t]
\centering
\includegraphics[width=\textwidth]{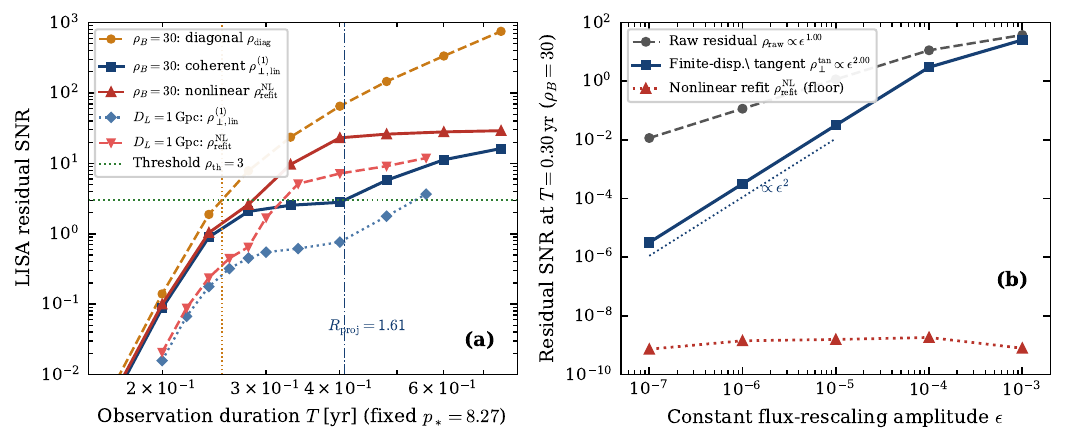}
\caption{Dissipative perturbations in the calibrated adiabatic model
($M=10^6M_\odot$, $\mu=10M_\odot$, $a_*=0.9$, $p_0=8.5$, $e_0=0.3$).
(a) For a transition at $p_*=8.27$, the coherent linear fit crosses
the threshold later than the nonlinear fit at both fixed $\rho_B=30$
and fixed $D_L=1\,\mathrm{Gpc}$. (b) For constant flux rescaling
at $T=0.30$ yr, the raw and tangent residuals scale as $\epsilon$
and $\epsilon^2$ at small amplitudes. The nonlinear residual remains
at the numerical floor.}
\label{fig:transition}
\end{figure*}

\section{Shared projection and interference}
\label{app:projection}

The LISA inner product is
$(a|b)=4\,\mathrm{Re}\int_0^\infty\tilde a\tilde b^*/S_n\,df$.
We use the parameter vector
$\boldsymbol\theta=(\ln M,\ln\mu,a_*,p_0,e_0,\Phi_{\phi,0},
\Phi_{r,0},\ln D_L)$. Write $\epsilon_{\rm tr}=\epsilon$,
$\Gamma_{ij}=(\partial_i h|\partial_j h)$,
$D_{i\alpha}=(\partial_i h|v_\alpha)$, and
$G^{(v)}_{\alpha\beta}=(v_\alpha|v_\beta)$.
The projected Gram matrix is
\begin{equation}
\mathcal{G}_{\alpha\beta}^\perp = G_{\alpha\beta}^{(v)} - D_{i\alpha}(\Gamma^+)^{ij} D_{j\beta},
\label{eq:Gperp}
\end{equation}
where $+$ denotes the Moore--Penrose inverse. To leading order,
\begin{align}
 \rho_{\rm diag}^2&=\epsilon_{\rm tr}^2\sum_\alpha\mathcal G^\perp_{\alpha\alpha},
 \quad \Xi=\frac{\sum_{\alpha\ne\beta}\mathcal G^\perp_{\alpha\beta}}
 {\sum_\alpha\mathcal G^\perp_{\alpha\alpha}},\notag\\
 \rho_{\perp,\rm lin}^2&=\epsilon_{\rm tr}^2
 \sum_{\alpha,\beta}\mathcal G^\perp_{\alpha\beta}
 =\rho_{\rm diag}^2(1+\Xi).
 \label{eq:Xi}
\end{align}
For the two orthonormal voices with tangent $v_1+v_2$,
$\Gamma=2$, $D_1=D_2=1$, and
$\mathcal G^\perp=\tfrac12\left(\begin{smallmatrix}1&-1\\-1&1\end{smallmatrix}\right)$.
Thus $\Xi=-1$, $\rho_{\rm diag}=|\epsilon|$, and $\rho_{\rm full}=0$.

To evaluate Eq.~\eqref{eq:fits}, set $j_{i\alpha}=\partial_i h_\alpha$.
Sum $(j_{i\alpha}|j_{j\beta})$ and $(j_{i\alpha}|v_\beta)$ over all
pairs for $\Gamma^{\rm full}_{ij}$ and $d_i^{\rm full}$, or only over
$\alpha=\beta$ for $\Gamma^{\rm orth}_{ij}$ and $d_i^{\rm orth}$.
The normal equations give
\begin{align}
\frac{\rho_{\rm full}^2}{\epsilon_{\rm tr}^2}
&=\sum_{\alpha,\beta}(v_\alpha|v_\beta)\nonumber\\
&\quad-(d^{\rm full})^{\mathsf T}(\Gamma^{\rm full})^+d^{\rm full},\nonumber\\
\frac{\rho_{\rm orth}^2}{\epsilon_{\rm tr}^2}
&=\sum_\alpha(v_\alpha|v_\alpha)\nonumber\\
&\quad-(d^{\rm orth})^{\mathsf T}(\Gamma^{\rm orth})^+d^{\rm orth}.
\label{eq:FTcontrol}
\end{align}
The orthogonal control recomputes both the fit and the raw power.
The diagonal estimate in Eq.~\eqref{eq:Xi} drops cross terms only
after projection.

For $P_{\mathcal T}$ the tangent projector, define the relative error
$\mathcal E(P)=\|P(\delta h-\epsilon v)\|/\|P\epsilon v\|$.
For the near-$2{:}1$ orbit $\|v_\perp\|/\|v\|=0.162$.
Projection amplifies the raw error by about $5.4$.
At $\epsilon=0.05$, $\mathcal E(I)=6.53\%$ and
$\mathcal E(I-P_{\mathcal T})=35.5\%$ (full) or $38.4\%$ (orthogonal).
At $\epsilon=10^{-3}$ the values are $0.131\%$, $0.71\%$, and $0.77\%$,
with $|\Delta(\rho_{\rm full}/\rho_{\rm orth})|=0.010\%$.

\begin{figure*}[t]
\centering
\includegraphics[width=\textwidth]{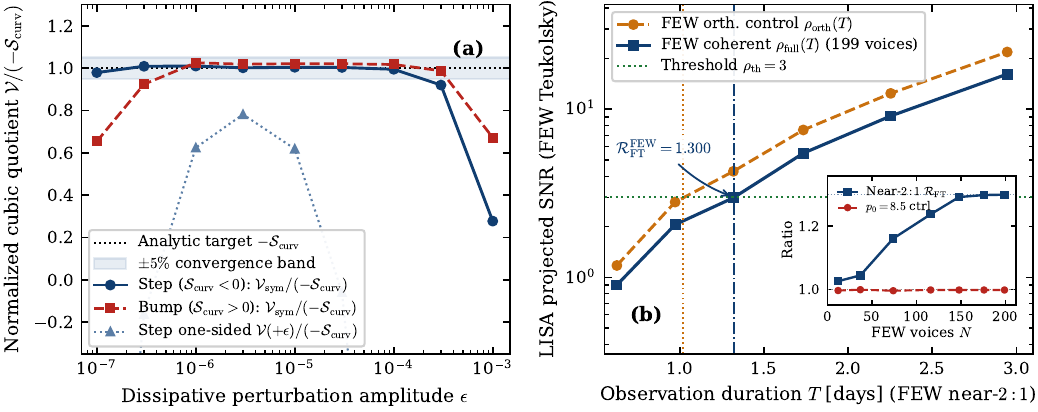}
\caption{Two tests of the projected residual. (a) Averaging the cubic
quotient over opposite perturbations recovers the predicted curvature
for a flux step and a localized bump. The shaded band spans $\pm5\%$.
(b) Near the $2{:}1$ frequency ratio, the orthogonal and coherent
waveforms reach $\rho_{\rm th}=3$ at $1.016$ and $1.321$ days.
The inset compares the critical-time ratio with the SNR ratio for
the resolved orbit at $p_0=8.5$ as the number of voices increases.}
\label{fig:control}
\end{figure*}

For Fig.~\ref{fig:control}(b), FEW v2.0.0 supplies Teukolsky fluxes
and amplitudes at $\theta_{\rm obs}=90^\circ$. Decreasing
$\varepsilon_{\rm mode}$ by decades from $10^{-1}$ to $10^{-7}$
retains $90.09\%$--$99.99999\%$ of the power. For $N=12$, 37, 74,
116, 148, 176, and 199 voices, $\mathcal R_{\rm FT}$ is $1.026$,
$1.044$, $1.161$, $1.238$, $1.293$, $1.299$, and $1.300$.
The first crossing coincides with the earliest sustained crossing
($\rho(T')\ge\rho_{\rm th}$ for all later sampled $T'$).

\section{Transition profiles and refitting}
\label{app:refit}

For Eq.~\eqref{eq:orb_step}, define $R_{\rm proj}=T_{\rm crit}^{\rm lin,(1)}
/T_{\rm crit}^{\rm diag}$ and $R_{\rm NL}=T_{\rm crit}^{\rm NL}
/T_{\rm crit}^{\rm lin,(1)}$. With singular-value decomposition
(SVD) whitening, the calibrated model in Fig.~\ref{fig:transition}(a)
gives $(R_{\rm proj},R_{\rm NL})
=(1.613,0.700)$ at $\rho_B=30$ and $(1.767,0.592)$ at
$D_L=1\,\mathrm{Gpc}$, where $\rho_B$ grows with $T$.
The 32-voice numerical FEW calculation at $\theta_{\rm obs}=60^\circ$
and $\varepsilon_{\rm mode}=10^{-3}$ gives $(1.086,0.861)$.

For constant $\delta_{\rm diss}=\epsilon$, rescaling $\mu$ and
$D_L$ by $1+\epsilon$ gives $v_\perp=0$ and $\rho_{\rm NL}=0$
at 0PA. In Fig.~\ref{fig:transition}(b), the raw and tangent SNR
exponents on $[10^{-7},10^{-5}]$ are $0.99996\pm0.00002$ and
$1.99995\pm0.00004$. Phase wrapping sets in at $\epsilon\gtrsim10^{-4}$.
The numerical refit floor is $(0.73$--$1.83)\times10^{-9}$.

For self-similar profiles ($t_*/T=0.5$, $\tau_*/T=0.08$),
$T_{\rm crit}^{\rm lin}\propto|\epsilon_{\rm tr}|^{-1/(2+\beta+\gamma)}$.
The exponent is $-1/2$ at fixed $\rho_B$ (fit $-0.477$) and
$-2/5$ at fixed $D_L$ (linear fit $-0.383$, nonlinear $-0.416$).
At $\epsilon_{\rm tr}=10^{-5}$, $\rho_{\rm NL}/\rho_{\perp,\rm lin}=1.012$.

\section{Curvature and threshold shifts}
\label{app:curvature}

Write $\delta\theta^i=\epsilon a^i+O(\epsilon^2)$ with
$a^i=(\Gamma^+)^{ij}(\partial_j h|v)$ and
$\mathcal B_{ij}=(I-P_{\mathcal T})\partial_i\partial_j h$.
The second-order parameter shift is tangent and has zero inner
product with $v_\perp$. The squared residual is therefore
\begin{equation}
\begin{aligned}
\rho_{\rm NL}^2
&=\epsilon^2\|v_\perp\|^2\\
&\quad+\epsilon^3\bigl[(v_\perp|w_\perp)
-(v_\perp|\mathcal{B}_{ij}a^ia^j)\bigr]\\
&\quad+\mathcal{O}(\epsilon^4).
\end{aligned}
\label{eq:curv_thm}
\end{equation}
Define $A=\|v_\perp\|^2$ and $C=(v_\perp|w_\perp-\mathcal B_{ij}a^ia^j)$.
At a simple crossing $\epsilon^2 A(T_L)=\rho_{\rm th}^2$,
$A'(T_L)\ne0$, expansion before strong phase wrapping gives
\begin{equation}
\begin{aligned}
T_{\rm crit}^{\rm NL}-T_L
&\simeq-\epsilon\frac{C(T_L)}{A'(T_L)},\\
R_{\rm NL}&\simeq1-\epsilon\frac{C(T_L)}{T_L A'(T_L)}.
\end{aligned}
\label{eq:Tcrit_curv}
\end{equation}
The tangent residual contains the same cubic signal term
$\epsilon^3(v_\perp|w_\perp)$. Subtraction yields Eq.~\eqref{eq:Scurv}.

Set $\Delta\rho^2=\rho_{\rm NL}^2-\rho_{\rm tan}^2$. On one smooth
local-minimum branch with a $C^5$ expansion,
\begin{equation}
 \mathcal V_{\rm sym}=
 \frac{\Delta\rho^2(\epsilon)-\Delta\rho^2(-\epsilon)}{2\epsilon^3}
 =-\mathcal S_{\rm curv}+O(\epsilon^2).
\end{equation}
This averages $\mathcal V(\pm\epsilon)=\Delta\rho^2(\pm\epsilon)/
(\pm\epsilon)^3$ and removes even powers of $\epsilon$ in
$\Delta\rho^2$. We use central differences in the nonlinear fit and
compute $(r_{\rm NL}-r_{\rm tan}|r_{\rm NL}+r_{\rm tan})$ from the
residual vectors over $10^{-7}\le\epsilon\le10^{-3}$.
The errors in Fig.~\ref{fig:control}(a) refer to
$[3\times10^{-7},10^{-4}]$ for the step
($\mathcal S_{\rm curv}=-1.873\times10^9$) and
$[10^{-6},3\times10^{-4}]$ for the bump
($\mathcal S_{\rm curv}=+4.657\times10^6$).

The complementary even quotient is
\begin{equation}
 D_4(\epsilon)=\frac{\Delta\rho^2(\epsilon)+\Delta\rho^2(-\epsilon)}
 {2\epsilon^4}.
\end{equation}
For the step, it converges to $-6.54\times10^{13}$ over
$3\times10^{-5}\le\epsilon\le3\times10^{-4}$.
At $\epsilon=10^{-3}$ the effective quartic coefficient is
$-4.9\times10^{13}$, explaining the sign reversal relative to
the cubic prediction.

\section{Flux evolution and mass scaling}
\label{app:flux}

In the equatorial plane the balance equations give
\begin{equation}
\begin{pmatrix}
\dot p\\
\dot e
\end{pmatrix}
=
\left[
\frac{\partial(E,L_z)}{\partial(p,e)}
\right]^{-1}
\begin{pmatrix}
\dot E_{\rm GR}+\delta\dot E\\
\dot L_{z,\rm GR}+\delta\dot L_z
\end{pmatrix}.
\end{equation}
With $\delta\dot E/\dot E_{\rm GR}=\delta\dot L_z/\dot L_{z,\rm GR}
=\delta_{\rm diss}(p,t)$, both fluxes acquire the same multiplier.
Using $ds=(\eta/M)dt$ and $\kappa_{\rm eff}=\kappa_{\rm Kerr}
[1+\delta_{\rm diss}(p,t)]$, the calibrated surrogate reads
\begin{align}
 \frac{dp}{ds}&=-\frac{64}{5}\kappa_{\rm eff}p^{-3}(1-e^2)^{3/2}
 \left(1+\frac78e^2\right),\notag\\
 \frac{de}{ds}&=-\frac{304}{15}\kappa_{\rm eff}e\,p^{-4}(1-e^2)^{3/2}
 \left(1+\frac{121}{304}e^2\right).
 \label{eq:flux_closed}
\end{align}
We calibrate $\kappa_{\rm Kerr}=0.867954$ using 264 FEW runs
at $(a_*,p_0,e_0)=(0.9,8.5,0.3)$ with the
\texttt{FastKerr\allowbreak Eccentric\allowbreak Equatorial\allowbreak Flux}
model~\cite{ChapmanBird2025}. The numerical benchmarks use
\texttt{KerrEccEqFlux} for the fluxes and
\texttt{AmpInterpKerrEccEq} for the amplitudes.
The bound, projection, and local curvature expansion are independent
of the flux prescription.

At $p=8.5$ the numerical and surrogate rates are $-0.01683$ and
$-0.01694$ for $\dot p$ ($0.68\%$ error), and $-9.28\times10^{-4}$
and $-9.09\times10^{-4}$ for $\dot e$ ($2.08\%$).
At $p=4.0401$ the corresponding pairs are $-0.1443$ and $-0.1578$
($9.31\%$), and $-0.01672$ and $-0.01781$ ($6.55\%$).

\begin{figure*}[t]
\centering
\includegraphics[width=\textwidth]{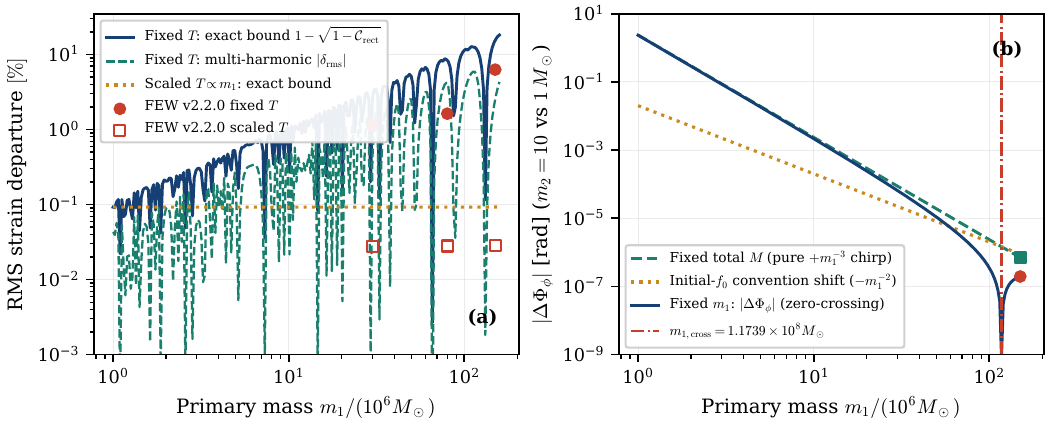}
\caption{Mass scaling at $(a_*,p_0,e_0)=(0.9,8.5,0.3)$.
(a) Coherence bounds and multiharmonic departures at fixed
$T=0.01\,\mathrm{yr}$ and scaled $T\propto m_1$. Circles and squares
show FEW v2.2.0 controls. (b) At fixed primary mass the initial
frequency shift and the adiabatic chirp have opposite signs.
Holding total mass fixed removes the former.}
\label{fig:mass}
\end{figure*}

Vacuum mass scaling takes $(M,T,\Delta t)$ to
$\lambda(M,T,\Delta t)$ at fixed $(\eta,a_*,J_0,\boldsymbol\Phi_0)$.
At $m_1=1.5\times10^8M_\odot$ the fixed and scaled windows give
FEW departures of $6.285\%$ and $0.02816\%$, below the respective
bounds $15.47\%$ and $0.0925\%$ [Fig.~\ref{fig:mass}(a)].

FEW normalizes frequencies by total mass. With $m_1$ in solar
units and $m_2=uM_\odot$, the phase shift relative to $u=1$ at
fixed primary mass is
\begin{align}
\Delta\Phi_\phi(m_1,u)
&=
-\frac{\Omega_\phi T}{t_\odot}
\frac{u-1}{(m_1+u)(m_1+1)}
\nonumber\\
&\quad+
\frac{1}{2}
\left.\frac{d\Omega_\phi}{ds}\right|_0
\frac{(u-1)T^2}{m_1^3t_\odot^2}.
\label{eq:signflip}
\end{align}
The zero at $1.1739\times10^8M_\odot$ lies in the FEW interval
$(1.1458$--$1.1925)\times10^8M_\odot$ without additional fitted
parameters [Fig.~\ref{fig:mass}(b)]. At fixed total mass the chirp
term can persist as the mass ratio changes.

\section{Parameter scan and convergence}
\label{app:numerics}

Table~\ref{tab:scan} reports 13 configurations at
$\epsilon_{\rm tr}=10^{-3}$, where higher orders matter.
Holding the quadrature grid fixed, fourth-order Runge--Kutta
integration with 100, 200, 400, 800, or 1600 steps agrees with
\texttt{DOP853} ($\mathrm{rtol}=10^{-12}$, $\mathrm{atol}=10^{-14}$)
to $|\Delta\Phi_\phi|\le2.9\times10^{-8}\,\mathrm{rad}$ and
$|\Delta\rho|/\rho\le1.1\times10^{-8}$. The roughly $5\%$ shifts
when the grid also changes reflect discretization of the inner
product and the spread among local minima.

SVD cutoffs of $10^{-8}$, $10^{-10}$, and $10^{-12}$ give the
same result to 15 digits (rounded to $1.075460$). Five optimization
starts gave a lowest minimum of $0.799$ and a spread of $0.27$.
Extending these checks to first postadiabatic self-force and
environmental waveforms~\cite{Wardell2023,Burke2024,MathewsPound2025,Lewis2026PseudoHam,Rahman2026DM}
and a time-dependent LISA response remains future work.

\begin{table*}[t]
\centering
\caption{
LISA parameter scan at $\rho_B=30$ and
$\epsilon_{\rm tr}=10^{-3}$.
The baseline parameters are
$M=10^6M_\odot$,
$a_*=0.9$, $p_0=8.5$, $e_0=0.3$,
$\eta=10^{-5}$, and $T=0.25\,\mathrm{yr}$.
Reported quantities are the raw, finite-displacement
tangent, first-order linear, and nonlinear-refit SNRs,
together with $\Xi(T)$ and the analytical
curvature coefficient $\mathcal{S}_{\rm curv}$.
}
\label{tab:scan}

\renewcommand{\arraystretch}{1.35}
\setlength{\tabcolsep}{7pt}

\begin{tabular}{@{}lccccccc@{}}
\toprule
Configuration
& $T$ (yr)
& $\rho_{\rm raw}$
& $\rho_\perp^{\rm tan}$
& $\rho_{\perp,\rm lin}^{(1)}$
& $\rho_{\rm refit}^{\rm NL}$
& $\Xi(T)$
& $\mathcal{S}_{\rm curv}$ \\
\midrule

Baseline (sky-avg., step)
& $0.25$ & $14.18$ & $6.93$ & $0.614$
& $0.81$ & $-0.9938$ & $-1.87\times10^9$ \\

$M=10^5M_\odot$ ($\eta=10^{-5}$)
& $0.05$ & $26.90$ & $21.23$ & $0.985$
& $5.67$ & $-0.9990$ & $-3.76\times10^9$ \\

$M=10^7M_\odot$ ($\eta=10^{-5}$)
& $1.50$ & $4.53$ & $0.90$ & $0.543$
& $0.60$ & $-0.9595$ & $-8.07\times10^7$ \\

$a_*=0.30$
& $0.25$ & $12.66$ & $5.38$ & $0.607$
& $1.44$ & $-0.9939$ & $-1.06\times10^9$ \\

$a_*=0.70$
& $0.25$ & $13.78$ & $6.50$ & $0.612$
& $1.02$ & $-0.9938$ & $-1.66\times10^9$ \\

$a_*=0.99$
& $0.25$ & $14.34$ & $7.10$ & $0.617$
& $1.13$ & $-0.9937$ & $-1.96\times10^9$ \\

$e_0=0.1$
& $0.25$ & $9.91$ & $3.41$ & $1.246$
& $1.26$ & $-0.9456$ & $-6.59\times10^8$ \\

$e_0=0.5$
& $0.25$ & $16.50$ & $8.69$ & $0.451$
& $2.20$ & $-0.9955$ & $-1.48\times10^9$ \\

$\eta=10^{-6}$
& $0.80$ & $13.03$ & $5.94$ & $1.215$
& $2.37$ & $-0.9534$ & $-2.62\times10^9$ \\

$\eta=10^{-4}$
& $0.08$ & $21.37$ & $13.01$ & $0.444$
& $0.48$ & $-0.9990$ & $-9.91\times10^8$ \\

Orbital bump ($p_*=8.485$)
& $0.30$ & $8.14$ & $1.15$ & $0.048$
& $0.055$ & $-0.9999$ & $+4.75\times10^6$ \\

Power law $(p_0/p)^2-1$
& $0.50$ & $14.37$ & $5.61$ & $0.026$
& $0.031$ & $-1.0000$ & $-7.03\times10^7$ \\

Modulated TDI A/E
& $0.25$ & $13.17$ & $6.46$ & $0.615$
& $0.85$ & $-0.9927$ & $-1.62\times10^9$ \\

\bottomrule
\end{tabular}
\end{table*}

\end{document}